\pdfoutput=1
\documentclass[conference]{IEEEtran}
\usepackage{cite}
\usepackage{amsmath,amssymb}
\usepackage{graphicx}
\usepackage{bm}
\def\tr{\mathrm{tr}}
\newtheorem{proposition}{Proposition}

\usepackage{pifont}
\newcommand{\cmark}{\ding{51}}
\newcommand{\xmark}{\ding{55}}
\usepackage{booktabs}

\begin{document}

\title{Fronthaul-Free Cell-Free Massive MIMO\\ via Cooperation of Access Points and a Base Station\\
}

\author{\IEEEauthorblockN{Wei Jiang}
\IEEEauthorblockA{\textit{Intelligent Networking Research Group}\\
\textit{German Research Center for Artificial Intelligence (DFKI)} \\
Kaiserslautern, 67663 Germany}
\and
\IEEEauthorblockN{Hans D. Schotten}
\IEEEauthorblockA{\textit{Department of
Electrical and Computer Engineering}\\
\textit{University of Kaiserslautern (RPTU)} \\
Kaiserslautern, 67663 Germany}
}

\maketitle

\begin{abstract}
The deployment of cell-free (CF) massive MIMO is hindered by the fronthaul network that connects hundreds of distributed access points (APs), which is costly to build and often not permitted. This paper proposes a fronthaul-free CF architecture in which the APs forward the decoded user data to a legacy macro base station over quasi-static wireless links in the access band. Analytical and numerical results demonstrate that the fronthaul-free system nearly doubles the sum spectral efficiency of the legacy base station alone and raises the median per-user spectral efficiency by an order of magnitude, that a single forwarding AP per far user suffices, and that the near users are almost unaffected, whereas CF with ideal fronthaul remains out of reach. Requiring neither fiber nor dedicated fronthaul radios, the proposed architecture is a practical solution for realizing distributed MIMO gains.
\end{abstract}

\section{Introduction}

In conventional cellular networks, base stations (BSs) are deployed at the center of each cell, so users near the cell edge often suffer a severe degradation in quality of service (QoS). Cell-free (CF) massive MIMO (CFmMIMO) overcomes this limitation with a large number of spatially distributed access points (APs) that cooperatively serve the users, ensuring uniformly high QoS across the coverage area \cite{Ref_ngo2017cellfree}. However, implementing such a fully distributed architecture is prohibitively challenging \cite{Ref_kim2022deployment}, because a large-scale fronthaul network must connect hundreds of AP sites. Laying the fiber demands trenching, drilling through existing structures, and cable conduits, and this construction work, rather than the equipment, has become the major cost and a barrier to commercial adoption \cite{Ref_kim2022deployment, Ref_zhang2024interdependent}. Cost is not the only barrier. Operators already struggle to acquire sites: residents object to new wireless installations, property owners demand high fees, and sensitive facilities such as airports and hospitals prohibit them. A fiber route needs permission from every owner along its path, which is often refused. Even where the budget allows it, the fronthaul is therefore often not permitted.

The fronthaul cost can be lowered by cheaper topologies \cite{furtado2022cell} or by multi-antenna APs, which reduce the number of sites \cite{Ref_jiang2024cost}. Wireless fronthaul avoids the fiber altogether, using millimeter-wave links~\cite{demirhan2022enabling}, integrated access and backhaul~\cite{jazi2023integrated}, or terahertz links~\cite{Li2024MDD}. More recently, the APs amplify-and-forward their signals to a multi-antenna hub~\cite{Demir2025impaired}, compute its sufficient statistics over the air~\cite{Shaik2025ota}, or quantize-and-forward their signals in the access band~\cite{Demir2026iaf}. These designs, however, need dedicated transceivers or spectrum, and the in-band variants carry signal samples rather than decoded user data to a hub that serves no users itself.

User-centric (UC) clustering \cite{Ref_buzzi2020usercentric, Ref_bjornson2020scalable} reduces the fronthaul load but not the need for a fronthaul link at every AP. For deployments where no fronthaul is available, this paper proposes a fronthaul-free (FF) CFmMIMO architecture that eliminates the fronthaul entirely by reusing a legacy macro base station as the gateway. The main contributions are as follows:
\begin{itemize}
\item \textit{Fronthaul-Free Design:} We propose an FF mechanism where the APs operate without any wired or wireless fronthaul; by reusing the legacy BS as the gateway, the architecture needs neither fiber nor dedicated fronthaul radios or spectrum, which simplifies deployment.
\item \textit{Two-Phase Uplink Protocol:} In a \textit{multi-access phase} all users transmit and the APs decode. In a \textit{forwarding phase} the APs forward the data of the far users (FUs) they have decoded while the near users (NUs) keep transmitting new data to the BS in the same band.
\item \textit{Singular Value Decomposition (SVD)-Based Forwarding Precoding:} We design a precoder for the quasi-static AP-to-BS links that is recomputed only rarely, in contrast to the downlink-only precoding of conventional CF systems.
\item \textit{Performance Analysis:} We derive the achievable uplink spectral efficiency of NUs and FUs with pilot contamination, where an FU is limited by the weaker of its two hops, and compare the scheme with four benchmarks.
\end{itemize}

Section II presents the system model, Section III the uplink protocol, Section IV the performance analysis, Section V the numerical results, and Section VI the conclusions.

\begin{figure}[!t]
    \centering
    \includegraphics[width=0.475\textwidth]{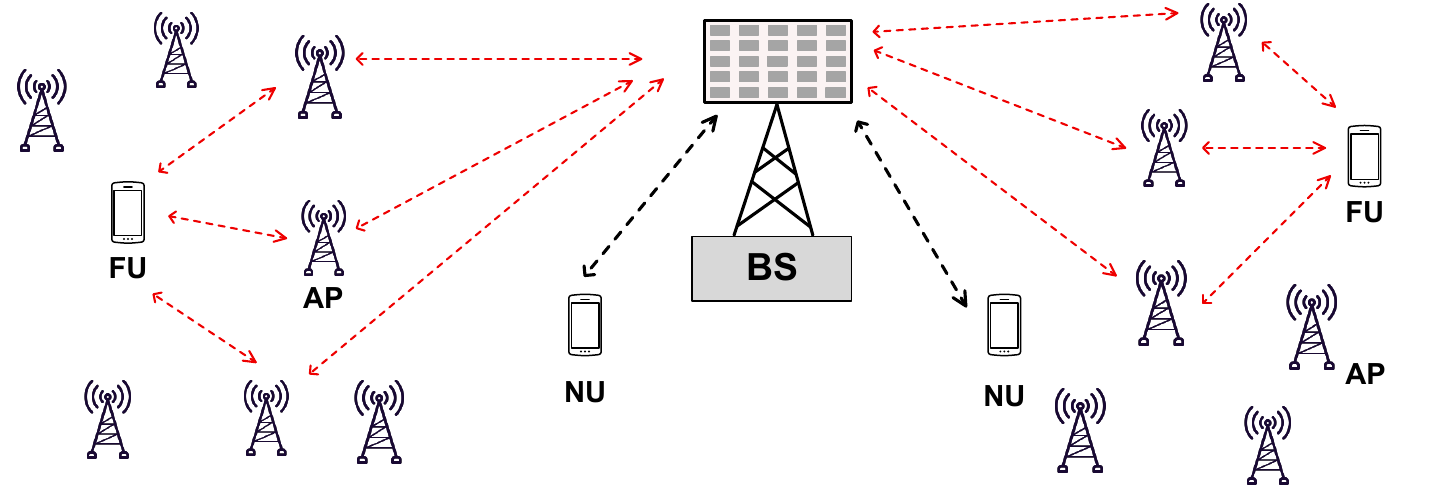}
    \caption{Proposed fronthaul-free cell-free massive MIMO architecture.}
    \label{diagram:FFCF}
\end{figure}
\section{System Model}
Consider the cell-free system without fronthaul in \figurename~\ref{diagram:FFCF}: a legacy BS with \(N_b\) co-located antennas and \(L\) distributed APs with \(N_a\) antennas each, \(N_b \gg N_a\), deployed in areas distant from the BS\footnote{The key distinction from conventional distributed antenna systems (DAS) \cite{Larsson2024Massive} lies in the AP-level processing and user-centric clustering. Unlike DAS where remote radio heads merely relay signals to a central unit, our APs perform active decoding and cooperative forwarding. Compared to relay systems \cite{Kramer2005Cooperative}, our APs serve multiple users simultaneously through multi-user MIMO techniques and adaptively form UC clusters. Table~\ref{tab:comparison} summarizes these distinctions.}. For parity with conventional CF systems, $N_b + L N_a = M$. The APs and the $K$ users are indexed by $\mathbb{L}= \{1,\ldots,L\}$ and $\mathbb{K}=\{1,\ldots,K\}$.
We consider time-division duplexing (TDD) and block fading. Each \textit{coherence block} of $\tau_c$ channel uses carries $\tau_p$ uplink pilots, $\tau_u$ uplink data symbols, and $\tau_d$ downlink data symbols, $\tau_c = \tau_p + \tau_u + \tau_d$, and the channels are estimated from the uplink pilots. In this paper, we focus on the uplink of the fronthaul-free system and leave the downlink for future work.

\begin{table}[t]
\centering
\caption{Comparison of the proposed fronthaul-free architecture with conventional approaches.}
\label{tab:comparison}
\begin{tabular}{lcccc}
\toprule
\text{Feature} & \text{FF} & \text{DAS} & \text{Relay} & \text{CFmMIMO} \\
\midrule
AP-level decoding                & \cmark & \xmark & \cmark (limited) & \cmark \\
Multi-user MIMO at APs            & \cmark & \xmark & \xmark           & \cmark \\
User-centric clustering           & \cmark & \xmark & \xmark           & \cmark \\
Joint transmission                & \cmark & \cmark & \cmark (limited)         & \cmark \\
Fronthaul-free                    & \cmark & \xmark & \cmark           & \xmark \\
\bottomrule
\end{tabular}
\end{table}

\subsection{User-Related Mobile Channels}
 Let $\mathbf{h}_{kl} \in \mathbb{C}^{N_a}$ be the channel vector between AP $l \in \mathbb{L}$ and user $k \in \mathbb{K}$. The antennas of an AP are closely spaced, so their channels are correlated, and we adopt the \textit{correlated} Rayleigh fading model $\mathbf{h}_{kl} \sim \mathcal{CN}(\mathbf{0}, \mathbf{R}_{kl})$ \cite{yu2004modeling}, drawn independently in each coherence block. Here, $\mathbf{R}_{kl} = \mathbb{E}\left[\mathbf{h}_{kl} \mathbf{h}_{kl}^H\right]$ is the spatial correlation matrix and $\beta_{kl} = \tr(\mathbf{R}_{kl}) / N_a$ the large-scale fading coefficient, which includes path loss and shadowing. The channel $\mathbf{h}_{k0} \in \mathbb{C}^{N_b}$ between user $k$ and the BS follows $\mathcal{CN}(\mathbf{0}, \mathbf{R}_{k0})$ in the same way.
The system supports $\tau_p$ orthogonal $\tau_p$-length pilot sequences, collected in $\boldsymbol{\Omega} = [\boldsymbol{\omega}_1, \ldots, \boldsymbol{\omega}_{\tau_p}] \in \mathbb{C}^{\tau_p \times \tau_p}$ with unit-magnitude elements, so that $\boldsymbol{\Omega}\boldsymbol{\Omega}^H = \tau_p\mathbf{I}_{\tau_p}$. User $k$ is assigned the pilot $\mathbf{i}_k \in \{\boldsymbol{\omega}_1, \ldots, \boldsymbol{\omega}_{\tau_p}\}$. For scalability, pilots are reused when $K > \tau_p$, which causes \textit{pilot contamination}; $\mathcal{P}_k$ denotes the set of users (including $k$) that share $\mathbf{i}_k$.

During uplink training, all users send their pilots simultaneously, and AP $l$ and the BS receive
\begin{equation}
\boldsymbol{\Psi}_l = \sqrt{p_u}\sum_{k\in\mathbb{K}} \mathbf{h}_{kl}\mathbf{i}_k^T + \mathbf{Z}_l, \quad
\boldsymbol{\Psi}_0 = \sqrt{p_u}\sum_{k\in\mathbb{K}} \mathbf{h}_{k0}\mathbf{i}_k^T + \mathbf{Z}_0,
\end{equation}
where $p_u$ is the user transmit power and $\mathbf{Z}_l \in \mathbb{C}^{N_a \times \tau_p}$, $\mathbf{Z}_0 \in \mathbb{C}^{N_b \times \tau_p}$ have independent and identically distributed (i.i.d.) $\mathcal{CN}(0,\sigma_z^2)$ entries with noise power $\sigma_z^2$.
Linear minimum mean squared error (MMSE) estimation \cite{SIG-093} gives $\hat{\mathbf{h}}_{kl} =  \sqrt{p_u}  \mathbf{R}_{kl} \boldsymbol{\Gamma}_{kl}^{-1} \boldsymbol{\psi}_{kl}$ (and similarly $\hat{\mathbf{h}}_{k0}$), where $\boldsymbol{\psi}_{kl} = \boldsymbol{\Psi}_l \mathbf{i}_k^*$ and
\begin{equation}
     \boldsymbol{\Gamma}_{kl}=p_u\tau_p\sum \nolimits_{k'\in \mathcal{P}_k } \mathbf{R}_{k'l} + \sigma_z^2\mathbf{I}_{N_a},
\end{equation} so that the estimates of users sharing a pilot are correlated.
The estimation error $\tilde{\mathbf{h}}_{kl}=\mathbf{h}_{kl} - \hat{\mathbf{h}}_{kl}$ has the covariance matrix
\begin{equation}
\boldsymbol{\Theta}_{kl}=\mathbb{E}\left[ \tilde{ \mathbf{h}}_{kl} \tilde{\mathbf{h}}_{kl}^H \right]=\mathbf{R}_{kl} - p_u \tau_p \mathbf{R}_{kl} \boldsymbol{\Gamma}_{kl}^{-1}\mathbf{R}_{kl},
\end{equation}
and $\hat{\mathbf{h}}_{kl} \sim \mathcal{CN}(\mathbf{0}, \mathbf{R}_{kl} - \boldsymbol{\Theta}_{kl})$ and $\tilde{\mathbf{h}}_{kl} \sim \mathcal{CN}(\mathbf{0}, \boldsymbol{\Theta}_{kl})$ are independent. For BS channels, replace $l\rightarrow 0$ and $N_a\rightarrow N_b$, i.e., $\boldsymbol{\Gamma}_{k0} = p_u\tau_p\sum_{k'\in\mathcal{P}_k}\mathbf{R}_{k'0} + \sigma_z^2\mathbf{I}_{N_b}$. The error covariance becomes $\boldsymbol{\Theta}_{k0} = \mathbf{R}_{k0} - p_u\tau_p\mathbf{R}_{k0}\boldsymbol{\Gamma}_{k0}^{-1}\mathbf{R}_{k0}$.

\subsection{AP-BS Quasi-Static Channels}

The BS and the APs are stationary and mounted high, so the AP--BS channels have no Doppler shift of their own. The dominant scatterers, such as buildings, trees, and terrain, are stationary as well, and moving vehicles or people are small and close to the ground, so they cause only negligible fluctuations. The AP--BS link is therefore \emph{quasi-static}: it remains effectively constant over a very large number of coherence blocks and needs to be estimated only rarely, with negligible pilot overhead. Let $\mathbf{H}_{l0} \in \mathbb{C}^{N_b \times N_a}$ denote the channel matrix from AP $l$ to the BS. Being elevated, the link is usually dominated by a line-of-sight (LoS) path, and we model it as the sum of an LoS component and a spatially correlated scattered component,
\begin{equation} \label{EQN_APBSchannel}
\mathbf{H}_{l0} = \sqrt{\frac{\zeta_l}{\kappa_l+1}}\Bigl[ \sqrt{\kappa_l}\, e^{j\varphi_l}\, \mathbf{a}_b(\theta_l)\mathbf{a}_a^H(\vartheta_l) + \mathbf{R}_{0}^{1/2} \mathbf{W}_{l} \mathbf{R}_{l}^{1/2} \Bigr],
\end{equation}
where $\zeta_l$ is the large-scale fading coefficient of the link, $\kappa_l \geqslant 0$ is the Rician factor, $\varphi_l$ is the phase of the LoS path, $\mathbf{a}_b(\theta_l)\in\mathbb{C}^{N_b}$ and $\mathbf{a}_a(\vartheta_l)\in\mathbb{C}^{N_a}$ are the array response vectors of the uniform linear arrays at the BS and at AP $l$ for the LoS angles $\theta_l$ and $\vartheta_l$, $\mathbf{W}_{l}$ has i.i.d. $\mathcal{CN}(0,1)$ entries, and $\mathbf{R}_{0}\in \mathbb{C}^{N_b \times N_b}$ and $\mathbf{R}_{l} \in \mathbb{C}^{N_a \times N_a}$ are the spatial correlation matrices of the scattered component at the BS and AP sides, normalized as $\tr(\mathbf{R}_{0})=N_b$ and $\tr(\mathbf{R}_{l})=N_a$. Hence, $\mathbb{E}[\|\mathbf{H}_{l0}\|_F^2] = \zeta_l N_b N_a$, and $\kappa_l = 0$ gives a non-LoS (NLoS) link with Kronecker-correlated Rayleigh fading. Since $\mathbf{H}_{l0}$ is static, we treat it as a deterministic matrix known at the BS and at AP $l$. The BS estimates it from occasional AP pilots, AP $l$ from an occasional downlink pilot of the BS, and both update it only rarely, as both the APs and BS are fixed.

\section{Two-Phase Uplink Transmission Protocol}

The process begins by classifying users into two groups: NUs and FUs, based on slowly-varying metrics, which are assumed known \textit{a priori}. For example, the set of NUs can be formed as $\mathbb{K}_0 = \{k : \beta_{k0} \geqslant \bar{\beta}_0\}$, where $\bar{\beta}_0$ stands for a threshold. Alternatively, a geometric criterion can be used, i.e.,  $\mathbb{K}_0 = \{k : d_k \leqslant d_0\}$ where $d_k$ is the user-BS distance and $d_0$ is a threshold radius. Users not in $\mathbb{K}_0$ are designated as FUs, denoted by $\mathbb{K}_f= \mathbb{K}- \mathbb{K}_0$. Subsequently, a UC cluster of APs, denoted $\mathbb{L}_k$, is determined for each FU $k \in \mathbb{K}_f$, following UC clustering \cite{Ref_buzzi2020usercentric, Ref_bjornson2020scalable}. An AP belongs to $\mathbb{L}_k$ only if it can decode the data of FU $k$ from its own received signal, as quantified in Section IV. Conversely, each AP $l$ maintains a set of associated users defined as $\mathbb{K}_l = \{k : l \in \mathbb{L}_k\}$. The choice of these thresholds governs the NU/FU split and the cluster sizes, creating a design parameter.

The uplink data transmission protocol operates in two consecutive phases. In \emph{Phase I: Uplink Multi-Access}, from $t=1$ to $\frac{\tau_u}{2}$, all users simultaneously transmit while every AP listens and detects the data symbols from its associated FUs. This is followed by \emph{ Phase II: Cooperative Forwarding and Multi-Access}, i.e., $t=[\frac{\tau_u}{2}+1, \tau_u]$, where APs precode and forward the previously received data while near users continue their direct transmission.

\subsection{Uplink Multi-Access Phase}
During this phase, all users (both near and far) simultaneously transmit their data symbols at the same time-frequency resource, as a standard operation in CF system uplink. Specifically, user \( k \) transmits the symbol block \( x_k\left[1:\frac{\tau_u}{2}\right] \), scaled by a power coefficient \( 0 \leqslant \eta_k \leqslant 1 \). These symbols are assumed to be zero-mean, have unit variance, and are mutually uncorrelated, and therefore the covariance matrix of the data vector \( \mathbf{x}\left[1:\frac{\tau_u}{2}\right] = \left[x_1\left[1:\frac{\tau_u}{2}\right], \ldots, x_K\left[1:\frac{\tau_u}{2}\right]\right]^T \) satisfies \( \mathbb{E}[\mathbf{x}\left[1:\frac{\tau_u}{2}\right]\mathbf{x}^H\left[1:\frac{\tau_u}{2}\right]] = \mathbf{I}_K \). As a result, AP \( l \) receives the signal
\begin{equation} \label{GS_uplink_RxsignalAP}
    \mathbf{y}_l\left[1:\frac{\tau_u}{2}\right] = \sqrt{p_u} \sum\limits_{k\in \mathbb{K}} \sqrt{\eta_k} \mathbf{h}_{kl} x_k\left[1:\frac{\tau_u}{2}\right] + \mathbf{z}_l\left[1:\frac{\tau_u}{2}\right],
\end{equation}
where the receiver noise is modeled as \( \mathbf{z}_l \sim \mathcal{CN}(\mathbf{0}, \sigma^2_z \mathbf{I}_{N_a}) \).

AP $l$ detects the symbols of its associated users $k \in \mathbb{K}_l$ with a local combining vector computed from its own channel estimates $\{\hat{\mathbf{h}}_{kl}\}_{k\in \mathbb{K}}$ and decodes their codewords. No other AP can assist in this step, so the rate of FU $k$ must not exceed the rate supported by its link to every AP in $\mathbb{L}_k$ in the presence of interference from all other users. Section IV quantifies this constraint; APs that cannot meet it are excluded from $\mathbb{L}_k$. Since a codeword spans many coherence blocks, an AP decodes it after its last block and forwards the re-encoded symbols in the Phase II slots of the following codeword. With a slight abuse of notation, we keep \( x_k\left[1:\frac{\tau_u}{2}\right] \) for the forwarded symbols. Simultaneously, the BS receives
\begin{equation} \label{GS_uplink_RxsignalBS}
    \mathbf{y}_0^{\text{I}}\left[1:\frac{\tau_u}{2}\right] = \sqrt{p_u} \sum\limits_{k\in \mathbb{K}} \sqrt{\eta_k} \mathbf{h}_{k0} x_k\left[1:\frac{\tau_u}{2}\right] + \mathbf{z}_0\left[1:\frac{\tau_u}{2}\right]
\end{equation}
with \( \mathbf{z}_0 \sim \mathcal{CN}(\mathbf{0}, \sigma^2_z \mathbf{I}_{N_b}) \).

\subsection{Cooperative Forwarding and Multi-Access}
The operation shifts to a cooperative transmission stage:
\begin{itemize}
\item \textit{APs (Forwarding Link):} Each AP precodes the data symbols $x_k\left[1:\frac{\tau_u}{2}\right] $ for its associated FUs, which were previously received, and forwards them to the BS.
\item \textit{Near Users (Direct Access Link):} Near users continue their transmission to the BS, sending data simultaneously with the APs' forwarding transmission. Specifically, each NU \( k \in \mathbb{K}_0 \) transmits the symbol \( x_k\left[\frac{\tau_u}{2}+1:\tau_u\right] \), scaled by \( 0 \leqslant \eta_k \leqslant 1 \).
\item \textit{Far Users:} Remain silent in this phase, as their data in the previous phase has already been captured and is being forwarded by the APs. That means each NU sends $\tau_u$ data symbols in the uplink transmission, while each FU is allowed to deliver $\tau_u/2$ data symbols to enable the fronthaul-free operation.
\end{itemize}

Let $\mathbf{v}_{kl}\in \mathbb{C}^{N_a}$ be the precoding vector for user $k$ at AP $l$. The transmitted signal from AP $l$ is $\mathbf{s}_l\left[\frac{\tau_u}{2}+1:\tau_u\right] = \sqrt{p_a}\sum\nolimits_{k\in \mathbb{K}_l} \sqrt{\eta_{kl}}\mathbf{v}_{kl} x_{k}$, where $p_a$ is the maximum AP transmit power and $\eta_{kl}\in [0,1]$ is the power coefficient for user $k$ at AP $l$. The per-AP power constraint $\mathbb{E}[\|\mathbf{s}_l\|^2]\leqslant p_a$ requires that $\sum_{k\in \mathbb{K}_l} \eta_{kl}\leqslant 1$. As a result, the BS receives
\begin{align} \label{GS_uplink_RxsignalBS_new_PhaseII} \nonumber
    \mathbf{y}_0^{\text{II}}&\left[\frac{\tau_u}{2}+1:\tau_u\right] \\ \nonumber =& \sqrt{p_u} \sum\nolimits_{k\in \mathbb{K}_0} \sqrt{\eta_k} \mathbf{h}_{k0} x_k\left[\frac{\tau_u}{2}+1:\tau_u\right] \\ \nonumber &+  \sum\nolimits_{l\in \mathbb{L}}  \mathbf{H}_{l0} \mathbf{s}_l+\mathbf{z}_0\left[\frac{\tau_u}{2}+1:\tau_u\right] \\ \nonumber
    =& \sqrt{p_u} \sum\limits_{k\in \mathbb{K}_0} \sqrt{\eta_k} \mathbf{h}_{k0} x_k\left[\frac{\tau_u}{2}+1:\tau_u\right] \\ + &\sqrt{p_a} \sum\limits_{l\in \mathbb{L}} \sum\limits_{k\in \mathbb{K}_l} \sqrt{\eta_{kl}} \mathbf{H}_{l0} \mathbf{v}_{kl}x_k\left[1:\frac{\tau_u}{2}\right] + \mathbf{z}_0\left[\frac{\tau_u}{2}+1:\tau_u\right].
\end{align}
Then, \eqref{GS_uplink_RxsignalBS_new_PhaseII} can be rewritten as
\begin{align} \label{GS_uplink_RxsignalBS_effectiveCHx}
    \mathbf{y}_0^{\text{II}} & \left[\frac{\tau_u}{2}+1:\tau_u\right]   \\ \nonumber =& \sqrt{p_u} \sum\limits_{k\in \mathbb{K}_0} \sqrt{\eta_k} \mathbf{h}_{k0} x_k\left[\frac{\tau_u}{2}+1:\tau_u\right]  \\ \nonumber +& \sqrt{p_a} \sum\limits_{k\in \mathbb{K}_f} \sum\limits_{l\in \mathbb{L}_k} \sqrt{\eta_{kl}} \mathbf{H}_{l0} \mathbf{v}_{kl}x_k\left[1:\frac{\tau_u}{2}\right] + \mathbf{z}_0\left[\frac{\tau_u}{2}+1:\tau_u\right] .
\end{align}
We define the effective forwarding channel of FU $k$ as $\mathbf{g}_k = \sum_{l\in \mathbb{L}_k} \sqrt{\eta_{kl}}\, \mathbf{H}_{l0} \mathbf{v}_{kl} \in \mathbb{C}^{N_b}$, which is deterministic and known at the BS, so that the forwarded term in \eqref{GS_uplink_RxsignalBS_effectiveCHx} reads $\sqrt{p_a}\sum_{k\in \mathbb{K}_f} \mathbf{g}_k x_k[1:\tau_u/2]$.

\subsection{SVD-Based Precoding for AP-to-BS Forwarding}
Unlike CF systems, where precoding is applied only at the APs for the downlink, the FF design requires precoding at the APs for their uplink forwarding to the BS. Since the AP--BS channels are quasi-static, the precoders can be derived from an SVD that is recomputed only rarely, so that the high computational cost of SVD in mobile MIMO channels is avoided.

Let $\mathbf{H}_{l0} = \mathbf{U}_l \boldsymbol{\Lambda}_l \mathbf{V}_l^H$ be the compact SVD of the channel of AP $l$, where $\mathbf{U}_l\in\mathbb{C}^{N_b\times N_a}$ and $\mathbf{V}_l\in\mathbb{C}^{N_a\times N_a}$ have orthonormal columns and $\boldsymbol{\Lambda}_l = \mathrm{diag}(\lambda_{l,1},\ldots,\lambda_{l,N_a})$ holds the singular values in descending order. AP $l$ forwards its $|\mathbb{K}_l|$ FUs on its $|\mathbb{K}_l|$ strongest eigenmodes: the FU with the $m$-th largest $\beta_{kl}$ among $k\in\mathbb{K}_l$ gets the mode index $m_k=m$ and the precoder
\begin{equation}
\mathbf{v}_{kl} = [\mathbf{V}_l]_{:,m_k}, \qquad k\in\mathbb{K}_l,
\end{equation}
where $[\cdot]_{:,m}$ denotes the $m$-th column, with the equal power split $\eta_{kl} = 1/|\mathbb{K}_l|$. This design has three properties. First, the streams forwarded by the same AP are orthogonal at the BS, since $\mathbf{H}_{l0}\mathbf{v}_{kl} = \lambda_{l,m_k}[\mathbf{U}_l]_{:,m_k}$. Second, an AP that forwards a single FU uses the dominant right singular vector, which maximizes the received power, $\max_{\|\mathbf{v}\|=1}\|\mathbf{H}_{l0}\mathbf{v}\|^2=\lambda_{l,1}^2$; for a pure LoS link, $\lambda_{l,1}^2=\zeta_l N_b N_a$, the full array gain of both ends. Third, AP $l$ needs only its own channel $\mathbf{H}_{l0}$, so that no channel state information is exchanged among the APs or distributed by the BS. The streams of different APs, including those of one FU forwarded by several APs, are in general not orthogonal. They are separated from each other and from the NU signals by the receive combining at the BS, which knows every effective channel $\mathbf{g}_k$ (Section IV).

\section{Performance Analysis}
This section analyzes the spectral efficiency (SE) of the proposed scheme, consisting of NUs in Phases I and II, and FUs. We omit the time index in the subsequent derivations for simplicity.

\subsection{Near Users' Spectral Efficiency}
\paragraph{NUs in Phase I} To recover $x_k$ from an NU $k\in \mathbb{K}_0$, a linear detection vector $\mathbf{d}_k \in \mathbb{C}^{N_b}$ based on  $\{\hat{\mathbf{h}}_{k0}\}_{k\in\mathbb{K}}$ is employed to compute a soft estimate:
\begin{equation} \label{GS_ULsoftestim}
    \hat{x}_k = \mathbf{d}_k^H \mathbf{y}_0^{\text{I}}
\end{equation}
Substituting \eqref{GS_uplink_RxsignalBS} into \eqref{GS_ULsoftestim} yields the soft estimate
\begin{equation}
\hat{x}_k = \sqrt{p_u} \sum\nolimits_{k'\in\mathbb{K}} \sqrt{\eta_{k'}} \mathbf{d}_k^H \mathbf{h}_{k'0} x_{k'} + \mathbf{d}_k^H \mathbf{z}_0,
\end{equation}
 resulting in the instantaneous signal-to-interference-plus-noise ratio (SINR) for NUs in Phase I, given by
\begin{align}
    &\gamma_k^{\text{(I)}} =\\ \nonumber
    &\frac{ \eta_k | \mathbf{d}_k^H \hat{\mathbf{h}}_{k0} |^2  }{  \mathbf{d}_k^H \left( \sum\limits_{k'\in \mathbb{K}\setminus \{k\}} \eta_{k'}  \hat{\mathbf{h}}_{k'0}\hat{\mathbf{h}}_{k'0}^H  + \sum\limits_{k'\in \mathbb{K}} \eta_{k'} \boldsymbol{\Theta }_{k'0} +\frac{\sigma_z^2}{p_u}\mathbf{I}_{N_b}\right) \mathbf{d}_k  }.
\end{align}

Here, $\mathbf{d}_k$ is an arbitrary detector, and two typical combining methods are applied, i.e.,
\begin{itemize}
    \item \textit{Maximal-ratio (MR) combining:} Its combining vector for user $k$ is given by  $\mathbf{d}_{k}^{mr} =    \hat{\mathbf{h}}_{k0}$.
    \item \textit{MMSE combining:} The MMSE combining vector aims to minimize the mean squared error (MSE) $\mathbb{E}[ |x_k - \mathbf{d}_{k}^H \mathbf{y}_0^{\text{I}}|^2 ]$ between \( x_k \) and its local estimate \( \hat{x}_{k} = \mathbf{d}_{k}^H \mathbf{y}_0^{\text{I}} \), yielding
\begin{align}
&\mathbf{d}_{k}^{mmse}= \nonumber \\
&\left[ p_u \sum\limits_{k'\in\mathbb{K}} \eta_{k'}\left( \hat{\mathbf{h}}_{k'0} \hat{\mathbf{h}}_{k'0}^{H} {+} \boldsymbol{\Theta }_{k'0} \right) {+} \sigma_z^2  \mathbf{I}_{N_b} \right]^{-1}     \hat{\mathbf{h}}_{k0}.
\end{align}
\end{itemize}

\paragraph{NUs in Phase II}
According to \eqref{GS_uplink_RxsignalBS_effectiveCHx}, the FU signals of Phase~I are replaced by the forwarded streams, which are mutually uncorrelated and have the known effective channels $\mathbf{g}_{k'}$. The covariance matrix of $\mathbf{y}_0^{\text{II}}$ given the channel estimates is therefore
\begin{align}
\mathbf{Q}_0^{\text{II}} ={}& p_u \sum\limits_{k'\in\mathbb{K}_0} \eta_{k'}\left( \hat{\mathbf{h}}_{k'0} \hat{\mathbf{h}}_{k'0}^{H} + \boldsymbol{\Theta }_{k'0} \right) \nonumber \\
&+ p_a \sum\limits_{k'\in\mathbb{K}_f} \mathbf{g}_{k'}\mathbf{g}_{k'}^H + \sigma_z^2  \mathbf{I}_{N_b},
\end{align}
and the NUs in Phase II have the instantaneous SINR
\begin{equation}
    \gamma_k^{\text{(II)}} = \frac{ p_u\eta_k | \mathbf{d}_k^H \hat{\mathbf{h}}_{k0} |^2  }{  \mathbf{d}_k^H \left( \mathbf{Q}_0^{\text{II}} - p_u\eta_k \hat{\mathbf{h}}_{k0}\hat{\mathbf{h}}_{k0}^H \right) \mathbf{d}_k  },
\end{equation}
which is maximized by $\mathbf{d}_k = (\mathbf{Q}_0^{\text{II}})^{-1}\hat{\mathbf{h}}_{k0}$.

\begin{proposition}
The achievable SE for an NU $k\in \mathbb{K}_0$ in the uplink of FF CFmMIMO systems in Phases I and II are formulated as
\begin{equation}
    R_k^{\text{(I)}}=\frac{\tau_u}{\tau_c}\mathbb{E} \Bigl[\log_2(1+\gamma_k^{\text{(I)}}) \Bigr],
\end{equation}
and
\begin{equation}
    R_k^{\text{(II)}}=\frac{\tau_u}{\tau_c}\mathbb{E} \Bigl[\log_2(1+\gamma_k^{\text{(II)}}) \Bigr],
\end{equation} respectively,
where the term \( \frac{\tau_u}{\tau_c} \) captures the overhead of uplink pilots $\tau_p$ and the shared resource with downlink transmission $\tau_d$. Since each phase occupies half of the $\tau_u$ uplink symbols, the SE of NU $k$ is $R_k^{\text{(nu)}} = \bigl(R_k^{\text{(I)}} + R_k^{\text{(II)}}\bigr)/2$.
\end{proposition}

\subsection{Far Users' Spectral Efficiency}
\paragraph{Access hop} AP $l\in\mathbb{L}_k$ applies a local combining vector $\mathbf{c}_{kl} \in \mathbb{C}^{N_a}$, based on its own channel estimates $\{\hat{\mathbf{h}}_{k'l}\}_{k'\in\mathbb{K}}$, to the signal in \eqref{GS_uplink_RxsignalAP}, i.e., $\hat{x}_k = \mathbf{c}_{kl}^H \mathbf{y}_l$. All $K$ users transmit in Phase I, so the instantaneous SINR is
\begin{equation}
    \gamma_{kl}^{\text{(ac)}} = \frac{ p_u\eta_k | \mathbf{c}_{kl}^H \hat{\mathbf{h}}_{kl} |^2  }{  \mathbf{c}_{kl}^H \left( \mathbf{Q}_l - p_u\eta_k \hat{\mathbf{h}}_{kl}\hat{\mathbf{h}}_{kl}^H \right) \mathbf{c}_{kl}  },
\end{equation}
where $\mathbf{Q}_l = p_u \sum_{k'\in\mathbb{K}} \eta_{k'}( \hat{\mathbf{h}}_{k'l} \hat{\mathbf{h}}_{k'l}^{H} + \boldsymbol{\Theta }_{k'l} ) + \sigma_z^2  \mathbf{I}_{N_a}$ is the covariance matrix of $\mathbf{y}_l$ given the channel estimates at AP $l$. The SINR is maximized by $\mathbf{c}_{kl} = \mathbf{Q}_l^{-1} \hat{\mathbf{h}}_{kl}$; MR combining applies as in Section IV-A.

\paragraph{Forwarding hop} To recover $x_k$ from an FU $k\in \mathbb{K}_f$, the BS applies a combining vector $\mathbf{f}_k \in \mathbb{C}^{N_b}$, based on $\{\mathbf{g}_{k'}\}_{k'\in\mathbb{K}_f}$ and $\{\hat{\mathbf{h}}_{k'0}\}_{k'\in\mathbb{K}_0}$, to compute a soft estimate:
\begin{equation}
    \hat{x}_k = \mathbf{f}_k^H \mathbf{y}_0^{\text{II}}.
\end{equation}
It has the instantaneous SINR
\begin{equation}
    \gamma_k^{\text{(fw)}} = \frac{ p_a | \mathbf{f}_k^H\mathbf{g}_{k} |^2  }{  \mathbf{f}_k^H \left( \mathbf{Q}_0^{\text{II}} - p_a \mathbf{g}_k\mathbf{g}_k^H \right) \mathbf{f}_k  },
\end{equation}
which is maximized by $\mathbf{f}_k = (\mathbf{Q}_0^{\text{II}})^{-1}\mathbf{g}_k$, while $\mathbf{f}_k = \mathbf{g}_k$ gives MR combining.
\begin{proposition} \label{Proposition2}
Let $R_k^{\text{(ac)}} = \min_{l\in\mathbb{L}_k} \mathbb{E}[\log_2(1+\gamma_{kl}^{\text{(ac)}})]$ and $R_k^{\text{(fw)}} = \mathbb{E}[\log_2(1+\gamma_k^{\text{(fw)}})]$ denote the ergodic rates of the access and forwarding hops. The achievable SE for an FU $k\in \mathbb{K}_f$ in the uplink of FF CFmMIMO systems is formulated as
\begin{equation}
    R_k^{\text{(fu)}}=\frac{1}{2}\left(\frac{\tau_u}{\tau_c}\right)\min\bigl\{ R_k^{\text{(ac)}},\, R_k^{\text{(fw)}} \bigr\},
\end{equation}
where the extra factor \( \frac{1}{2} \) captures the fact that FUs transmit their data symbols across two phases. Each FU needs two channel uses for each data symbol, one channel use for uplink multiple access, while another for the serving APs to forward it. That is the main cost of this fronthaul-free operation. The access-hop rate is the decodability constraint: every AP in $\mathbb{L}_k$ must decode the codeword of FU $k$ on its own. The cluster is therefore chosen among the candidate APs, taken in descending order of $\beta_{kl}$, as the set that maximizes $R_k^{\text{(fu)}}$, which contains the single strongest AP as the smallest case.
\end{proposition}

\section{Performance Evaluation}
\subsection{Simulation Setup and Benchmarks}
A total of $M=256$ antennas serve $K=10$ users, which are uniformly distributed in a circular cell of radius $1$\,km. The FF system has a BS with $N_b=64$ antennas at the cell center and $L=24$ APs with $N_a=8$ antennas each, uniformly distributed between $300$\,m and $1$\,km from the BS. Each coherence block has $\tau_c=200$ symbols: $\tau_p=K/2=5$ pilots, so that two users share each pilot, and the rest for uplink data ($\tau_d=0$). The user links follow the three-slope path-loss model of \cite{Ref_ngo2017cellfree} with $142.7$\,dB at $1$\,km towards the BS and the APs alike, $8$\,dB shadow fading, and the Gaussian local scattering model \cite[Sec.~2.6]{SIG-093} with a $10^\circ$ angular standard deviation for all uniform linear arrays. The transmit powers are $p_u=100$\,mW and $p_a=600$\,mW; the bandwidth is $5$\,MHz, the noise figure $9$\,dB, and the noise power spectral density $-174$\,dBm/Hz. For the AP--BS links in \eqref{EQN_APBSchannel}, we consider two cases of the 3GPP urban macro model \cite{3GPP38901} at $2$\,GHz with a BS height of $25$\,m and an AP height of $10$\,m. In the \emph{LoS case}, which represents planned AP sites, all links have the LoS path loss, $4$\,dB shadow fading, and $\kappa_l=9$\,dB; in the pessimistic \emph{NLoS case}, all links have the NLoS path loss, $6$\,dB shadow fading, and $\kappa_l=0$. Users within $d_0=500$\,m of the BS are NUs. Each FU has four candidate APs, its serving AP (the strongest AP that serves no other FU yet) and the next three strongest by $\beta_{kl}$, from which the cluster $\mathbb{L}_k$ is chosen by the decodability rule of Proposition~\ref{Proposition2}. All users transmit at full power, and MMSE combining is used unless stated otherwise.

The FF scheme is compared with four benchmarks under the same user locations, channel realizations, combining, and SE bound. \textit{1) Legacy BS alone:} No APs; all users transmit to the BS in all $\tau_u$ symbols, also reported with $N_b=256$ antennas. \textit{2) Relaying:} Conventional relaying with the same APs and precoding, where the NUs stay silent while the APs forward. \textit{3) Heterogeneous network (HetNet):} The APs act as small cells with ideal wired backhaul under the same user association. The BS decodes the NUs and each AP its FU in all $\tau_u$ symbols, without Phase~II. \textit{4) CF with ideal fronthaul:} The cell has $32$ uniformly distributed eight-antenna APs, which decode all users jointly with centralized combining \cite{Ref_bjornson2020scalable}.

\begin{table}[!t]
\centering
\caption{Per-user SE percentiles and average sum SE [bit/s/Hz] for $K=10$ and $d_0=500$\,m}
\label{tab:results}
\footnotesize
\begin{tabular}{@{}l@{\hspace{5pt}}ccc@{\hspace{7pt}}cc@{}}
\toprule
 & \multicolumn{3}{c}{Per-user SE (MMSE)} & \multicolumn{2}{c@{}}{Sum SE} \\
\cmidrule(lr){2-4}\cmidrule(l){5-6}
Scheme & 5\% & 50\% & 95\% & MMSE & MR \\
\midrule
Proposed FF (LoS AP--BS) & 0.11 & 1.85 & 5.96 & 23.2 & 13.7 \\
Proposed FF (NLoS AP--BS) & 0.11 & 1.79 & 5.46 & 21.6 & 12.0 \\
FF without the rule (LoS) & 0.01 & 0.25 & 5.44 & 10.0 & -- \\
\midrule
Relaying & 0.08 & 1.64 & 4.87 & 19.4 & 13.6 \\
Legacy BS alone & 0.00 & 0.22 & 5.64 & 12.2 & 10.2 \\
Legacy BS, 256 antennas & 0.00 & 0.78 & 7.70 & 20.4 & 17.0 \\
HetNet, wired small cells & 0.16 & 3.29 & 9.75 & 38.9 & 35.8 \\
CF, ideal fronthaul & 1.99 & 5.39 & 10.55 & 57.5 & 45.1 \\
\bottomrule
\end{tabular}
\end{table}

\begin{figure}[!t]
    \centering
    \includegraphics[width=0.9\columnwidth]{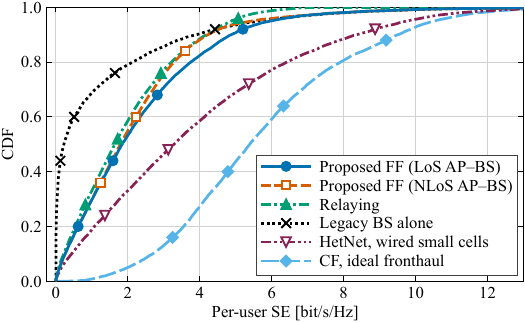}
    \caption{CDF of the per-user SE (MMSE, $K=10$, $d_0=500$\,m).}
    \label{fig:cdf}
\end{figure}

\subsection{Numerical Results}
Table~\ref{tab:results} and the cumulative distribution function (CDF) in \figurename~\ref{fig:cdf} show the results for $1000$ random locations of the users and APs.

\textit{1) Gain over the legacy BS:} With LoS AP--BS links, the FF scheme achieves $1.9$ times the sum SE of the legacy BS alone and raises the median per-user SE from $0.22$ to $1.85$\,bit/s/Hz. The gain comes from the FUs, whose median SE increases from $0.09$ to $1.76$\,bit/s/Hz, while the NUs lose less than $3\%$ of their median SE, because MMSE combining with the known $\mathbf{g}_k$ suppresses the forwarded streams. About $14\%$ of the FUs obtain a lower SE than with the legacy BS alone, since the distance rule ignores the shadow fading. A legacy BS with $256$ antennas reaches $88\%$ of the FF sum SE but only $0.78$\,bit/s/Hz median per-user SE, so the gain lies in the spatial distribution, not in the antenna count.

\textit{2) Forwarding sets:} The decodability rule selects a single AP for $100\%$ of the FUs with LoS links and for $96\%$ with NLoS links, because the access hop limits the rate of $99.9\%$ and $83\%$ of the FUs, respectively; a second AP raises the NLoS sum SE by $0.6\%$. The rule is indispensable: if all four candidate APs forward every FU, the weakest AP of each cluster dictates the rate, the sum SE falls to $10.0$\,bit/s/Hz, and $43\%$ of the FUs end below the legacy BS alone (Table~\ref{tab:results}).

\textit{3) Gain of spatial reuse:} The sum SE of the FF scheme is $20\%$ higher than that of relaying, because the NUs transmit in both phases. This gain requires interference suppression: with MR combining, the two sum SEs are almost equal, and the NUs lose about $50\%$ of their median SE to the forwarded streams.

\textit{4) Cost of removing the fronthaul:} The FF scheme reaches $60\%$ of the sum SE of the HetNet with wired small cells; with LoS links the access hop limits almost every FU, whose SE is therefore half of that in the HetNet, as stated after Proposition~\ref{Proposition2}. It reaches $40\%$ of the sum SE of CF with ideal fronthaul and has a much lower 5th-percentile SE, because the joint-processing gain is lost. With NLoS AP--BS links, the sum SE decreases by only $7\%$.

\begin{figure}[!t]
    \centering
    \includegraphics[width=0.9\columnwidth]{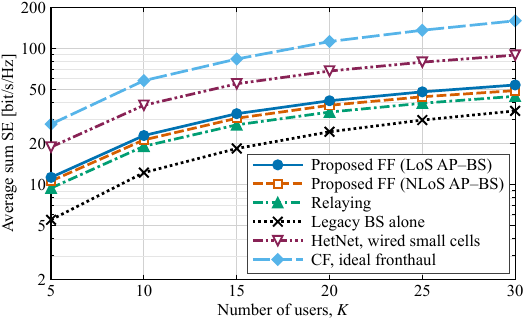}
    \caption{Average sum SE versus $K$ (MMSE, $d_0=500$\,m).}
    \label{fig:userload}
\end{figure}

\begin{figure}[!t]
    \centering
    \includegraphics[width=0.9\columnwidth]{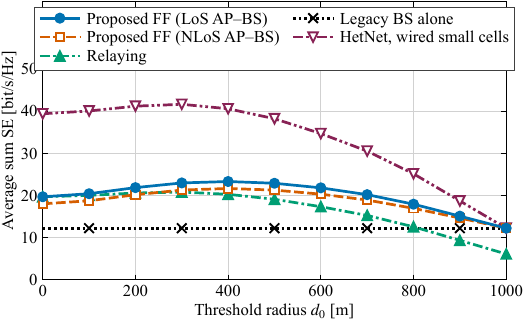}
    \caption{Average sum SE versus $d_0$ (MMSE, $K=10$).}
    \label{fig:threshold}
\end{figure}

\figurename~\ref{fig:userload} shows that the order of the schemes is the same for all $K$. The gain of the FF scheme (LoS) over the legacy BS decreases from a factor of $2.0$ at $K=5$ to $1.5$ at $K=30$, because fewer FUs are then served by their strongest AP. \figurename~\ref{fig:threshold} shows the impact of the threshold radius. For $d_0=0$, all users are FUs, and the FF scheme (LoS) coincides with relaying; for $d_0=1$\,km, all users are NUs, and it coincides with the legacy BS alone. The sum SE is highest at about $d_0=400$\,m, and $d_0=500$\,m is within $2\%$ of this maximum, so the threshold is not critical in this range.

\section{Conclusions}
This paper studied a fronthaul-free cell-free massive MIMO architecture in which the APs decode the far users and forward their data to a legacy macro BS in the access band, while the near users keep transmitting. With LoS AP--BS links and MMSE combining, it achieves $1.9$ times the sum SE of the legacy BS alone and raises the median per-user SE by an order of magnitude, with $20\%$ more sum SE than relaying but only $40\%$ of that of CF with ideal fronthaul. One forwarding AP per far user suffices, because the access hop limits almost every far user. Fronthaul-free APs are therefore an incremental upgrade of existing macro cells rather than a substitute for CF. Future work includes the downlink, multiple cells, power control, the BS's own Phase~I observation of the far users, and imperfect knowledge of the AP--BS channels.

\bibliography{main}
\end{document}